\documentclass[
    aps,
    prl,
    reprint,
    superscriptaddress,
    nobibnotes,
    preprintnumbers
]{revtex4-2}

\usepackage{amsmath,amssymb}
\usepackage{bm}
\usepackage{graphicx}
\usepackage{dcolumn}
\usepackage{booktabs}
\usepackage{xcolor}
\usepackage{hyperref}
\usepackage{physics}
\usepackage{orcidlink}
\usepackage{bbm}
\usepackage{tikz}
\usepackage{subcaption}
\usetikzlibrary{arrows.meta,decorations.markings}

\newcommand{\ie}{{\it i.e.~}}

\hypersetup{
    colorlinks=true,
    linkcolor=blue!60!black,
    citecolor=blue!60!black,
    urlcolor=blue!60!black
}

\usepackage{placeins}

\usepackage{tikz}
\usetikzlibrary{arrows.meta,decorations.markings,
                decorations.pathmorphing}

\definecolor{IBMblue}{HTML}{648FFF}
\definecolor{IBMorange}{HTML}{FE6100}
\definecolor{IBMpurple}{HTML}{785EF0}
\definecolor{IBMpink}{HTML}{DC267F}
\definecolor{IBMyellow}{HTML}{FFB000}
\definecolor{IBMblack}{HTML}{111111}

\tikzset{
  tthree photon/.style={
    line width=1.05pt,
    draw=orange!75!black,
    decorate,
    decoration={snake,amplitude=1mm,segment length=3.5mm,
      pre length=1mm,post length=1mm}
  },
  tthree weak/.style={
    line width=1.05pt,
    draw=orange!75!black,
    decorate,
    decoration={snake,amplitude=0.7mm,segment length=2.5mm,
      pre length=0.5mm,post length=0.5mm}
  },
  tthree scalar/.style={
    line width=1.05pt,
    dashed,
    draw=orange!75!black
  },
  tthree fermion/.style={
    very thick,
    draw=blue!65!black,
    postaction={decorate},
    decoration={
      markings,
      mark=at position 0.5 with
        {\arrow{Stealth[length=2.2mm]}}
    }
  },
  tthree electron/.style={
    tthree fermion,
    double=white,
    double distance=0.7pt
  }
}

\begin{document}

\preprint{IPPP/26/100}

\title{Virtually transparent: a quantum computing framework for tunnelling of the third kind}

\author{Steven Abel\,\orcidlink{0000-0003-1213-907X}}
\affiliation{Institute for Particle Physics Phenomenology and Department of Mathematical Sciences, Durham University, DH1 3LE, UK\\[0.35em]}

\author{Michael Spannowsky\,\orcidlink{0000-0002-8362-0576}}
\affiliation{Institute for Theoretical Physics, Campus S\"ud, Karlsruhe Institute of Technology, D-76128 Karlsruhe, Germany\\[0.35em]}
\affiliation{\mbox{Institute for Quantum Materials and Technologies, Karlsruhe Institute of Technology, Karlsruhe 76131, Germany}}

\author{Simon Williams\,\orcidlink{0000-0001-8540-0780}}
\email[Corresponding author: ]{simon.williams@kit.edu}
\affiliation{Institute for Theoretical Physics, Campus S\"ud, Karlsruhe Institute of Technology, D-76128 Karlsruhe, Germany\\[0.35em]}
\affiliation{\mbox{Institute for Quantum Materials and Technologies, Karlsruhe Institute of Technology, Karlsruhe 76131, Germany}}

\begin{abstract}

Tunnelling of the third kind, that is barrier penetration by conversion to a virtual freely-propagating species, is a relativistic field-theoretic effect with no equivalent in single-particle quantum mechanics. We present a quantum-computing framework for simulating this phenomenon non-perturbatively for a scalar Yukawa theory, which we implement using tensor-networks. As it is a process that is controlled by one interaction vertex on each side of the wall, it suggests a new kind of factorised Padé approximant, with one factor per side. The measured non-perturbative transmission is captured by this factorised Padé approximant with striking accuracy. As it is a higher-order effect, it establishes the possibility of precision physics on such platforms.

\end{abstract}

\maketitle


\section{Introduction}

\begin{figure*}[htbp]
\centering

\begin{subfigure}[b]{0.49\textwidth}
  \centering
  \resizebox{\linewidth}{!}{%
  \begin{tikzpicture}[scale=0.78,color=IBMblack]

    \fill[gray!15] (-1.0,-1.95) rectangle (1.0,1.95);
    \draw[gray!65] (-1.0,-1.95) -- (-1.0,1.95);
    \draw[gray!65] ( 1.0,-1.95) -- ( 1.0,1.95);

    \node[font=\small] at (0, 1.56) {blocks $A^\mu$};
    \node[font=\small] at (0,-1.56) {passes $\psi$};

    \coordinate (L) at (-2.15,0);
    \coordinate (R) at ( 2.15,0);

    \draw[tthree photon] (-5,0) -- (L);
    \draw[tthree photon] (R) -- (5,0);

    \node[orange!75!black] at (-3.65,0.59)
      {$A^\mu_{\mathrm{in}}$};
    \node[orange!75!black] at (3.65,0.59)
      {$A^\mu_{\mathrm{out}}$};

    \draw[tthree fermion]
      (L) .. controls (-1.55,1.48)
      and (1.55,1.48) .. (R);

    \draw[tthree fermion]
      (R) .. controls (1.55,-1.48)
      and (-1.55,-1.48) .. (L);

    \fill[blue!65!black] (L) circle (1.7pt);
    \fill[blue!65!black] (R) circle (1.7pt);

    \node[blue!65!black] at (-1.72, 1.12) {$\psi$};
    \node[blue!65!black] at ( 1.72,-1.12) {$\bar\psi$};

    \draw[thin] (-1.0,-2.00) -- (-1.0,-2.50);
    \draw[thin] ( 1.0,-2.00) -- ( 1.0,-2.50);

    \draw[{Stealth[length=1.6mm]}-{Stealth[length=1.6mm]}]
      (-1.0,-2.25) -- (1.0,-2.25)
      node[midway,fill=white,inner sep=2pt] {$d$};

  \end{tikzpicture}%
  }
  \caption{}
  \label{fig:t3k}
\end{subfigure}
\hfill
\begin{subfigure}[b]{0.49\textwidth}
  \centering
  \resizebox{\linewidth}{!}{%
  \begin{tikzpicture}[scale=0.78,color=IBMblack]

    \fill[gray!15] (-1.0,-1.95) rectangle (1.0,1.95);
    \draw[gray!65] (-1.0,-1.95) -- (-1.0,1.95);
    \draw[gray!65] ( 1.0,-1.95) -- ( 1.0,1.95);

    \node[font=\small] at (0, 1.56) {blocks $\phi$};
    \node[font=\small] at (0,-1.56) {passes $\psi$};

    \coordinate (L) at (-2.15,0);
    \coordinate (R) at ( 2.15,0);

    \draw[tthree scalar] (-5,0) -- (L);
    \draw[tthree scalar] (R) -- (5,0);

    \node[orange!75!black] at (-3.65,0.35)
      {$\phi_{\mathrm{in}}$};
    \node[orange!75!black] at (3.65,0.35)
      {$\phi_{\mathrm{out}}$};

    \draw[tthree fermion]
      (L) .. controls (-1.55,1.48)
      and (1.55,1.48) .. (R);

    \draw[tthree fermion]
      (R) .. controls (1.55,-1.48)
      and (-1.55,-1.48) .. (L);

    \fill[blue!65!black] (L) circle (1.7pt);
    \fill[blue!65!black] (R) circle (1.7pt);

    \node[blue!65!black] at (-1.72, 1.12) {$\psi$};
    \node[blue!65!black] at ( 1.72,-1.12) {$\bar\psi$};

    \draw[thin] (-1.0,-2.00) -- (-1.0,-2.50);
    \draw[thin] ( 1.0,-2.00) -- ( 1.0,-2.50);

    \draw[{Stealth[length=1.6mm]}-{Stealth[length=1.6mm]}]
      (-1.0,-2.25) -- (1.0,-2.25)
      node[midway,fill=white,inner sep=2pt] {$d$};

  \end{tikzpicture}%
  }
  \caption{}
  \label{fig:t3k_0}
\end{subfigure}

\caption{Tunnelling of the third kind.
(a) In the original proposal of Ref.~\cite{Gies:2009wx},
a photon traverses an opaque wall of thickness $d$ via
a virtual fermion loop, with the intermediate fermions
free to propagate through the wall.
(b) In our Yukawa analogue, the photons are replaced
by scalar particles, with the barrier preventing direct
scalar propagation whilst leaving fermion propagation
unaffected.}
\end{figure*}
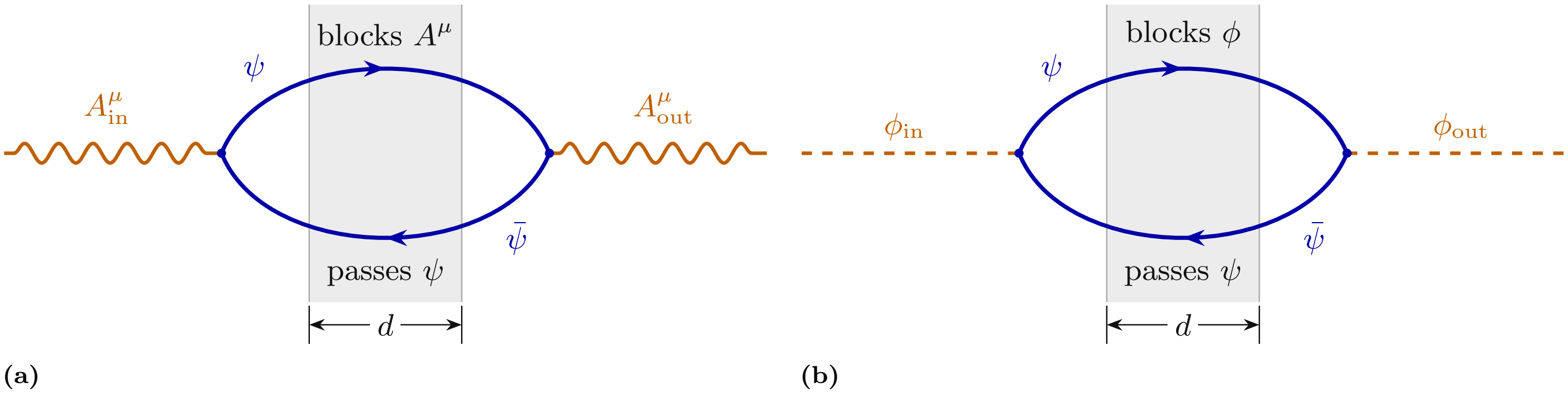

Tunnelling of the third kind (T3K) is barrier transmission mediated by a virtual intermediate state of a different species. In the original proposal of \cite{Gies:2009wx}, a photon couples to a virtual fermion--antifermion pair which crosses a photon-opaque wall and recombines into an outgoing photon. The essential condition for this process to be dominant is ``species selection'': namely the wall repels the incoming particle, but allows the fermion fields to pass through unimpeded. The two vertices of a one-loop diagram can then lie on opposite sides of the wall, as in Fig.~\ref{fig:t3k}, with the transmission being admitted by these next-to-leading perturbative processes. 

In essence this mechanism is the first non-trivial extension of the familiar vacuum-polarization physics of QED \cite{Uehling:1935uj,Schwinger:1951nm}. It can be thought of as a manifestation of the  spatially non-local propagation which is generated when virtual degrees of freedom are integrated out, and is of interest because, if it can be realised in nature, it is a way of exposing the physics beyond the Born level.   It differs from ordinary tunnelling, in which the incident species typically has an evanescent wave inside a finite barrier: in T3K the incident particle is completely excluded from the barrier. It also differs from photon regeneration through an on-shell axion or some other weakly interacting particle, where a real intermediate particle crosses the wall before reconversion \cite{VanBibber:1987rq,Redondo:2010dp}.

Early studies of the phenomenon were carried out in \cite{Dobrich:2011en,Karbstein:2011ja,Dobrich:2012sw,Dobrich:2012jd}, which established that an external magnetic field can substantially amplify the transmission and bring it within reach of light-shining-through-walls experiments. A complementary strand \cite{Gardiner:2012qy} reinterpreted the process as a direct manifestation of the effective spatial non-locality generated when the virtual species is integrated out, and proposed a cavity-QED analogue in which a neutral atom crosses a barrier by splitting into a virtual excited state and photon. These were followed by the first real-time lattice simulation \cite{Mou:2017gnm}, in which quantum fermions are coupled to a classical gauge/Higgs system where the gauge field is excluded from a central box by superconducting slabs, finding agreement with perturbative expectations to within a factor of two. That treatment was semi-classical however, and could achieve only order of magnitude agreement with theoretical expectations: only the fermions were quantised, while the gauge and Higgs fields remained classical. Thus,  a  genuinely quantum, non-perturbative treatment of this specifically relativistic field theoretical phenomenon is well  motivated. 

In the present work we study T3K in an analogous system, namely the modified Yukawa theory which in the continuum limit has Lagrangian
\begin{equation}
 \mathcal L~=~ \frac12(\partial_\mu\phi)^2
 -\frac12 m_\phi^2(x)\phi^2
 +\bar\psi(i\!\not\!\partial-m_\psi)\psi
 -g\phi\bar\psi\psi~,
 \label{eq:yukawa}
\end{equation}
where $m_{\phi}^2 (x)\geq 0$ is a space dependent mass-squared for the $\phi$ particle, which replaces the incident photon of standard T3K. In order to produce the effective barrier scalar penetration should be turned off inside it. To do this we remove the gradient coupling $(\partial_\mu\phi)^2$ across it, decoupling the two halves of the scalar field on either side. Thus the third-kind tunnelling set-up for the system in this work is schematically as shown in Fig.~\ref{fig:t3k_0}. 

In the original QED setup, the superconducting slabs suppress
electromagnetic propagation through the mass of the photon. As the present scalar
model instead removes gradient coupling across the
interface, its electromagnetic equivalent 
is be an ideal magnetic mirror, \ie a dual 
superconductor with a magnetic-monopole condensate. Nevertheless the same physical picture applies. 

Here we will focus on the dynamics in $(1+1)$ dimensions, for which the bulk continuum Hamiltonian corresponding to the Lagrangian in Eq.~\eqref{eq:yukawa} is
 \begin{align}
H ~= ~ \int dx\,\Bigg\{&
  \frac{1}{2}{\pi}^{\,2}
  +\frac{1}{2}\bigl(\partial_x{\phi}\bigr)^2
  +\frac{1}{2}m_\phi^2{\phi}^{\,2}
 \label{eq:yukawa_hamiltonian_continuum}
 \\
+\,\bar \psi &
  \left(-i\gamma_1\,\partial_x+m_f\right)\psi
  +g{\phi}
  \left(\bar{\psi}\psi-\mathcal{C}(x)\right)
\Bigg\}~,\nonumber
\end{align}
where  we set $c=\hbar=1$, where $ \pi = \partial_0 \phi$, and where we take $\gamma_0 = \sigma_z$ and $\gamma_1 = i \sigma_y$, with the constant $\mathcal{C}$ implementing normal ordering.
In two space-time dimensions, the fermion field is a two-component Dirac spinor, $\psi=(\psi_1,\psi_2)^T$.

In this work we simulate this system using real-time Hamiltonian dynamics on tensor networks. The continuous system will be latticised, with
  the Hamiltonian from Eq.~\eqref{eq:yukawa_hamiltonian_continuum} acting over $N$ sites of a Matrix-Product-State (MPS) tensor network~\cite{Vidal:2003pmm,Daley:2004yta,Schollwoeck:2010uqf,Haegeman:2011zz,Buyens:2013yza,Pichler:2015yqa,Banuls:2019rao}. 
An MPS represents the many-body wavefunction through local tensors with a
controlled maximum bond dimension. 

The details of the simulation framework are as follows. We use the methods of Refs.~ \cite{Abel:2026gao,Abel:2026gyu,Abel:2026ysl} which we can briefly specialise to the present case. As in \cite{Abel:2026gao}, we use a staggered discretisation for the fermions, in which their two components are carried by neighbouring lattice sites,
\begin{equation}
\psi(x_{2j})\simeq\frac{1}{\sqrt{2a}}
\begin{pmatrix}
c_{2j}\\ c_{2j+1}
\end{pmatrix}~,
\end{equation}
where $c_n$ obey the fermionic anticommutation relations~\cite{KogutSusskind1975,Susskind1977}, and where $a$ is the lattice spacing. Henceforth we set $a=1$. Each staggered mode is either empty or occupied, thus requiring a two-level register to describe them. By contrast, the scalar field has a continuous field amplitude and conjugate momentum at each site. This will be represented directly by the quadrature operators $\hat q_{n=1\ldots N}$ of the Hilbert spaces of the local oscillators on the lattice, known as a qumodes~\cite{Abel:2024kuv}, namely we identify  
$\phi(x_n)\sim \hat q_n$. The local Hilbert space for the scalars on each lattice site can be implemented on the MPS using the truncated Discrete Variable Representation (DVR) basis as described in \cite{Abel:2026gyu,Abel:2026ysl}. The advantage of this basis is that it is accurate, while maintaining the diagonality of the operator $\hat q$, which has significant advantages for the efficiency of the simulation, as will become clear. 
In the T3K context we also need to simulate a potential barrier for the scalar. We will do this by removing couplings to the tensors at positions `$b$' and `$b+1$' of the barrier. 

\begin{figure}[tbp]
  \centering
  \resizebox{\linewidth}{!}{%
    \begin{tikzpicture}[
      x=1cm,y=1cm,
      font=\large,
      scalar site/.style={
        circle,
        draw=orange!75!black,
        fill=orange!10,
        line width=0.8pt,
        minimum size=10mm,
        inner sep=1pt
      },
      fermion site/.style={
        circle,
        draw=blue!65!black,
        fill=blue!8,
        line width=0.8pt,
        minimum size=10mm,
        inner sep=1pt
      },
      scalar link/.style={
        draw=orange!75!black,
        line width=1.5pt
      },
      fermion link/.style={
        draw=blue!65!black,
        line width=1.5pt
      },
      yukawa link/.style={
        draw=violet!70!black,
        line width=0.9pt
      }
    ]

      \fill[black!5]
        (4.22,2.85) rectangle (4.78,6.15);
      \draw[black!25,densely dashed]
        (4.5,2.85) -- (4.5,6.15);

      \node at (4.5,7.10)
        {Interface at $(b,b+1)$};

      \node[anchor=east,text=orange!75!black]
        at (-1.15,5.6) {Scalar};
      \node[anchor=east,text=blue!65!black]
        at (-1.15,3.6) {Fermion};

      \foreach \j/\lab in {
        0/{b-2},1/{b-1},2/{b},
        3/{b+1},4/{b+2},5/{b+3}
      } {
        \pgfmathsetmacro{\xx}{1.8*\j}

        \node[scalar site] (S\j)
          at (\xx,5.6) {$\hat q_{\lab}$};

        \node[fermion site] (F\j)
          at (\xx,3.6) {$c_{\lab}$};

        \draw[yukawa link]
          (S\j.south) -- (F\j.north)
          node[midway,right=2pt,text=violet!70!black] {$g$};
      }

      \foreach \j/\k in {0/1,1/2,3/4,4/5} {
        \draw[scalar link] (S\j.east) -- (S\k.west);
      }

      \foreach \j/\k in {0/1,1/2,2/3,3/4,4/5} {
        \draw[fermion link] (F\j.east) -- (F\k.west);
      }

      \draw[scalar link] (S2.east) -- (4.18,5.6);
      \draw[scalar link] (4.82,5.6) -- (S3.west);

      \node[
        text=red!75!black,
        fill=black!5,
        inner sep=0pt,
        font=\Large
      ] at (4.5,5.6) {$\times$};

      \node[
        text=red!75!black,
        fill=white,
        inner sep=2pt
      ] at (4.5,6.43)
        {$(\hat q_b-\hat q_{b+1})^2$ removed};

      \foreach \yy in {5.6,3.6} {
        \node at (-0.85,\yy) {$\cdots$};
        \node at (9.85,\yy) {$\cdots$};
      }

      \node[text=blue!65!black] at (4.5,2.65)
        {Fermion hopping across the interface retained};

    \end{tikzpicture}%
  }
  \caption{Hamiltonian couplings in the lattice Yukawa model.
    The scalar nearest-neighbour coupling
    $-\hat q_b\hat q_{b+1}$ is removed, creating an ideal
    barrier to direct scalar propagation across the interface.
    Fermionic hopping across the same link remains intact.
    Vertical links indicate the on-site Yukawa interaction
    with coupling $g$.}
  \label{fig:barrier}
\end{figure}
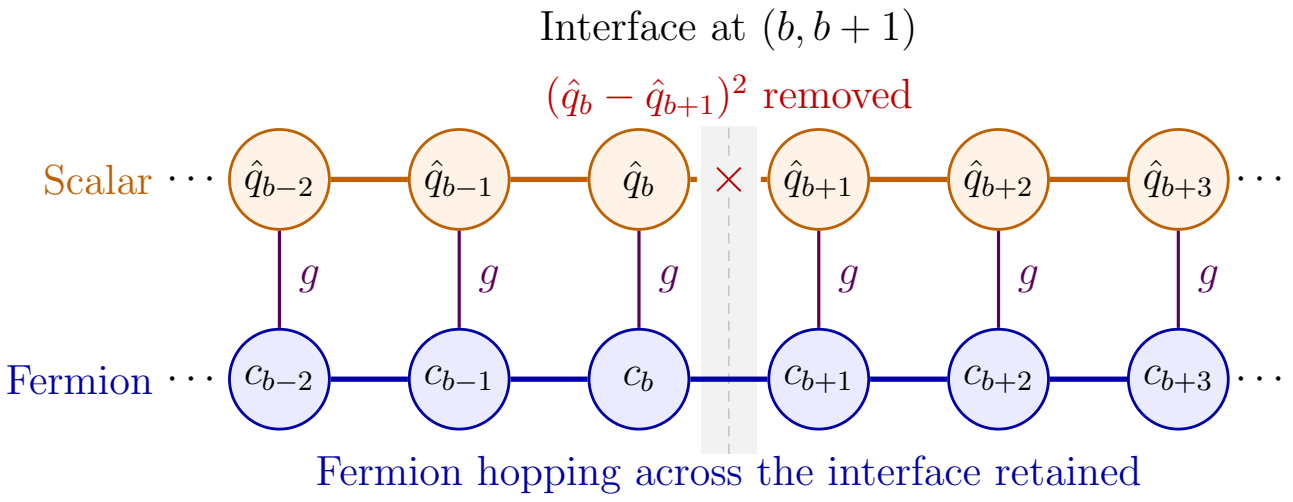

Thus in total our Hamiltonian is 
\begin{align}
H~=~{}&\sum_{n=0}^{N-1}
\left[
\frac{\hat p_n^2}{2}
+\frac{m_\phi^2}{2}\hat q_n^2 +\frac{z_n}{2} \hat q_n^2
\right]
~-~\,\sum_{n\neq b}^{N-2}\hat q_n\hat q_{n+1}
\nonumber\\
&-\,\frac{i}{2}\sum_{n=0}^{N-2}
\left(c_n^\dagger c_{n+1}-c_{n+1}^\dagger c_n\right)
\,+\, m_f\sum_{n=0}^{N-1}(-1)^n c_n^\dagger c_n
\nonumber\\
&\,+\,g\sum_{n=0}^{N-1}\hat q_n
\left[(-1)^n c_n^\dagger c_n-C_n\right]~,
\label{eq:yukawa_hamiltonian}
\end{align}
where $m_\phi^2$ is now a constant, and where we make the identification of Ref.~\cite{Abel:2025zxb}, namely $\hat q_n=\,\phi(x_n)$ and $\hat p_n=
\pi(x_n)$. Here $z_n$ takes the value $1$ at both the lattice boundary and adjacent to the barrier, and $2$ in the interior. In other words the barrier consists of the removal of the entire $(\hat q_{b+1}-q_b)^2$ term from the Hamiltonian.
The normal-ordering term becomes ${\cal C} \equiv C_n=(-1)^n(P_-)_{nn}$, where $P_\pm$ projects onto the positive/negative-frequency modes of the free lattice Dirac Hamiltonian. 
Generally fermionic statistics can be imposed through a Jordan-Wigner (JW) transformation. However, in (1+1) dimensions, the associated parity strings cancel from the nearest-neighbour hopping terms on the lattice with open boundary conditions. 
The configuration is shown in Fig.~\ref{fig:barrier}. 

It is straightforward to see that the scalar feels a Neumann boundary condition at the barrier because of the missing couplings there (as indeed it does at the boundaries as well).
Indeed, removing the gradient terms across $(b,b+1)$ results in two disentangled and disconnected scalar
chains, with the field value being  able to jump across the barrier with no penalty. By contrast, hopping across
the same interface remains unchanged for the fermions, which continue to propagate unimpeded.  

For this theory we will, as described in \cite{Abel:2026gao}, be considering the above MPS configuration as a realistic approximation of what should ultimately be feasible on hybrid quantum computing platforms. 
Ultimately this architecture could be realised on  hybrid  oscillator--qubit frameworks of the kind discussed for superconducting and trapped-ion platforms in~\cite{Crane:2026Hybrid,Araz:2024hybrid}. 
Indeed for implementation on genuine quantum hardware, the pure scalar terms generate entirely Gaussian dynamics which can easily be realised on many continuous variable devices. Meanwhile fermionic hopping simply requires entangling gates between neighbouring qubits. By contrast the Yukawa term generates a displacement of the scalar momentum controlled by the fermionic occupation. This requires an onsite non-Gaussian operation in the photonic implementation; measurement-based methods for generating non-Gaussian operations are discussed in Refs.~\cite{Sabapathy:2019ybd,Abel:2024kuv}.


The real-time dynamics of the system are simulated using time-evolving block decimation (TEBD) on an MPS, employing a second-order Trotter decomposition of the lattice Hamiltonian in Eq.~\eqref{eq:yukawa_hamiltonian} \cite{Vidal:2003pmm,Daley:2004yta,Paeckel:2019yjf}. The free vacuum $\vert\Omega_0\rangle$ is obtained through imaginary-time evolution, following the procedure described in Ref.~\cite{Abel:2025pxa}. An incoming scalar wavepacket is then prepared to the left of the barrier,
\begin{equation}
    \vert\Psi_0\rangle = \mathcal{N} A^\dagger \vert\Omega_0\rangle,
    \qquad
    A^\dagger = \sum_{n<b+1} \left(\alpha_n\hat q_n+\beta_n\hat p_n\right),
\end{equation}
where $\mathcal{N}$ is a normalisation constant and the  coefficients $\alpha_n$ and $\beta_n$ are constructed from the positive-frequency scalar modes. The spatial profile of the incoming wavepacket is taken to be
\begin{equation}
    f_n \propto 
    \exp\left[-\frac{(n-n_0)^2}{4\sigma^2}+ik_0 n\right].
\end{equation}
The Yukawa interaction is switched on smoothly whilst the wavepacket is spatially separated from the barrier. Specifically, we evolve with the time-dependent Hamiltonian
\begin{equation}
    H(t)=H_0+s(t)H_{\mathrm{Y}}+s^2(t)H_{\mathrm{ct}},
\end{equation}
where $H_{\mathrm{Y}}$ contains the Yukawa interaction, $H_{\mathrm{ct}}$ contains the counterterms, and $s(t)$ interpolates smoothly between zero and unity. Both the wave-packet state and the vacuum are evolved under the same Hamiltonian.

As discussed above, the scalar degrees of freedom are represented in a truncated DVR basis, obtained by diagonalising the position operator in the truncated Fock space,
\begin{equation}
    V^\dagger \hat q V = \mathrm{diag}(q_1,\ldots,q_d).
\end{equation}
All remaining operators are transformed accordingly, such that the two representations are unitarily equivalent at fixed local dimension $d$. In this basis, the scalar nearest-neighbour interaction generates diagonal gates of the form
\begin{equation}
    \left[U_{n,n+1}^{(\phi)}\right]_{ab,a'b'} = e^{i\Delta t q_a q_b} \delta_{aa'}\delta_{bb'},
\end{equation}
whose application scales as $\mathcal{O}(d^2\chi^2)$, rather than $\mathcal{O}(d^4\chi^2)$ for a dense scalar two-site gate, where $\chi$ is the MPS bond dimension.

Further computational improvements are obtained by exploiting the block-diagonal structure associated with fermion-number conservation, employing a randomised truncated singular value decomposition, and combining successive Trotter layers. For the parameters considered here, these latter optimisations provide the dominant reduction in computational cost. We verify the numerical equivalence of the Fock and DVR implementations, finding agreement in the transmitted scalar weight to better than $10^{-7}$ when employing the same Trotter decomposition and exact singular value decomposition.

To quantify the transmission, we calculate the vacuum-to-one-particle transition amplitudes
\begin{equation}
    B_j(t)=\langle\Omega(t)|a_j|\Psi(t)\rangle,
\end{equation}
where $a_j$ annihilates a scalar in the $j$th normal mode of either of the two disconnected scalar chains. Defining the projected scalar weights on either side of the barrier as
\begin{equation}
    N_{L,R}(t)=\sum_{j\in L,R}|B_j(t)|^2,
\end{equation}
we extract the transmission fraction
\begin{equation}
    P_{\mathrm{trans}}(t)=
    \frac{N_R(t)}{N_L(t)+N_R(t)}.
    \label{eq:transmission}
\end{equation}


\section{Results}

\begin{figure*}
\centering
\includegraphics[width=\textwidth]{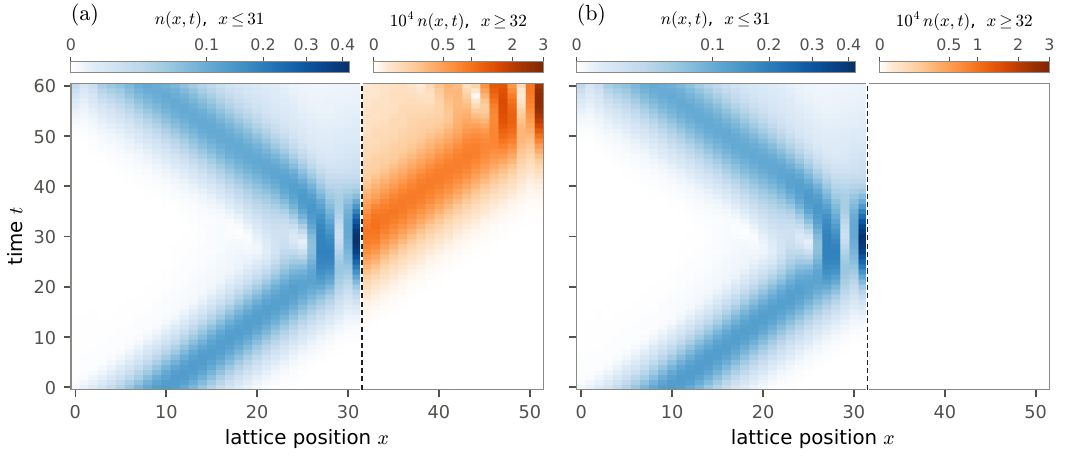}
\caption{Time evolution of the local scalar occupation number $n(x,t)$ for a scalar wavepacket incident on an impenetrable barrier (vertical dashed line) between lattice sites $31$ and $32$. (a) For a Yukawa coupling of $g=0.5$, the incident wavepacket is predominantly reflected, with a small transmitted component emerging on the far side of the barrier through tunnelling of the third kind. (b) In the absence of a coupling between the scalar and fermion fields ($g=0$), the wavepacket is entirely reflected. The occupation number to the right of the barrier is rescaled by a factor of $10^4$ in both panels to make the transmitted signal visible.}
\label{fig:spacetime}
\end{figure*}

The emergence of tunnelling of the third kind is illustrated in Fig.~\ref{fig:spacetime}, which shows the real-time evolution of a scalar wavepacket incident on the barrier. The central energy of the incident wavepacket, $\omega(k_0)=0.849$, lies well below the free fermion--antifermion threshold $2m_f=1.5$. For $g=0.5$, the incident wavepacket reaches the barrier at $t\simeq28$ and is predominantly reflected. Despite the absence of any direct scalar coupling across the barrier, a second, much weaker wavepacket emerges on the opposite side and propagates towards the right-hand boundary, as shown in the left hand panel of Fig.~\ref{fig:spacetime}.

To quantify the transmission, we sum the one-particle transition density on either side of the barrier and calculate the fraction of the total projected scalar weight lying to its right. Averaging this quantity over the interval $46\leq t\leq60$, following the interaction of the incident wavepacket with the barrier, gives
\begin{equation}
    \bar P = \frac{1}{15}\sum_{t=46}^{60}
    \frac{N_R(t)}{N_L(t)+N_R(t)}.
    \label{eq:Pbar}
\end{equation}
For $g=0.5$ we obtain $\bar P=8.57\times10^{-4}$.

Switching off the Yukawa interaction results in complete reflection, as shown in the left panel of Fig.~\ref{fig:spacetime}. These observations confirm that transmission requires both the Yukawa interaction and fermion propagation across the barrier. The transmission is therefore mediated by the virtual fermions propagating across the barrier.

\subsection{Resolving higher-order contributions}

\begin{figure}[t]
\centering
\includegraphics[width=\columnwidth]{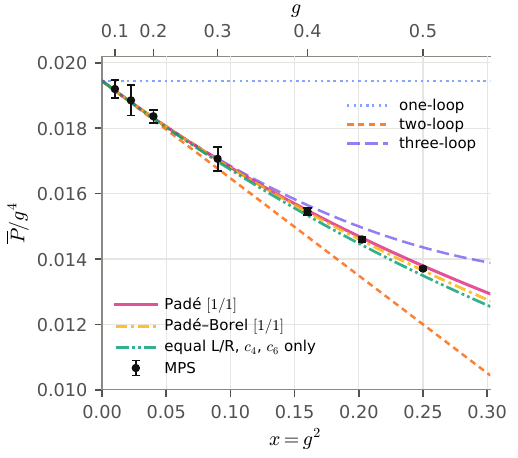}
\caption{Reduced transmission $F=\bar P/g^4$ as a function of $x=g^2$. The MPS results (black points) are compared with lattice perturbation theory through three loops and the corresponding Pad\'e and Pad\'e--Borel resummations. The equal left/right dressing approximation uses only the one and two-loop coefficients. All curves are obtained independently of the MPS data. Error bars denote estimated systematic numerical uncertainties.}
\label{fig:Fweak}
\end{figure}

Figure~\ref{fig:Fweak} compares the transmission obtained from the MPS simulations with lattice perturbation theory through three loops. At leading order, transmission proceeds via a single fermion loop with one Yukawa vertex on either side of the barrier, giving an amplitude proportional to $g^2$. To isolate the higher-order contributions, it is therefore convenient to consider the reduced transmission
\begin{equation}
    F(x)\equiv\frac{\bar P}{g^4} =c_4+c_6x+c_8x^2+\mathcal{O}(x^3),
    \label{eq:Fseries}
\end{equation}
where $x=g^2$ and $c_n$ denotes the coefficient of $g^n$ in the perturbative expansion of $\bar P$.

We calculate these coefficients directly in lattice perturbation theory, using the same Hamiltonian, initial wavepacket and measurement protocol as in the MPS simulations. Since the free scalar propagator is block diagonal across the barrier, transmission arises entirely through the fermionic response. Expanding this response order by order in the Yukawa coupling allows us to calculate the transmitted amplitude through $\mathcal{O}(g^6)$. Consistently expanding the normalised transmission fraction in Eq.~\eqref{eq:Pbar}, including the corresponding mass counterterms, gives $c_4=0.01945$, $c_6=-0.02978$, and $c_8=0.03768$. In this representation, the one-loop prediction is constant, whilst the slope and curvature at the origin are determined by the two and three-loop contributions, respectively.

To estimate the numerical uncertainties in Fig.~\ref{fig:Fweak}, we examine the convergence of $\bar P$ with respect to the local scalar dimension $d$, the MPS bond dimension $\chi$ and the Trotter step $\Delta t$. At $g=0.5$, increasing $d$ from 8 to 10 and $\chi$ from 96 to 128 changes the transmission by $0.173\%$ and $0.024\%$, respectively, whilst halving $\Delta t$ from $0.1$ to $0.05$ produces a change of $0.104\%$. State preparation and singular value decomposition introduce a further estimated uncertainty of $0.047\%$. Adding these contributions linearly gives a total relative numerical uncertainty of $0.35\%$.

Where equivalent convergence tests are unavailable, we interpolate the absolute changes in $\bar P$ between neighbouring couplings on a logarithmic scale, or adopt the relative change at the nearest available coupling when interpolation is not possible. The resulting uncertainties range from $0.35\%$ to $2.46\%$ and represent estimates of systematic numerical effects.

As can be seen from Fig.~\ref{fig:Fweak}, successive perturbative corrections alternate about the MPS results. At $g=0.5$, the one-loop prediction overestimates the transmission by $41.9\%$, whilst the two-loop prediction underestimates it by $12.4\%$. Including the three-loop contribution reduces the discrepancy to $4.75\%$. This exceeds the estimated numerical uncertainty by more than an order of magnitude, demonstrating sensitivity to contributions beyond three loops.

This alternating behaviour motivates the use of Pad\'e approximants \cite{Pade:1892,BakerGravesMorris,Brezinski}
for the quantum field theory~\cite{Samuel:1995jc,Ellis:1995jv,Ellis:1997sb,Gracey:2026}, which is expected to be at best asymptotic. The rational form of Pad\'e approximants appears to capture more information about the quantum field theory, in particular the location and influence of its singularities, in a way that no finite truncation can.
Matching the first three coefficients of Eq.~\eqref{eq:Fseries} gives the $[1/1]$ Pad\'e approximant
\begin{equation}
    F_{[1/1]}(x)
    =c_4+\frac{c_6x}{1-(c_8/c_6)x}.
    \label{eq:pade11}
\end{equation}
Alternatively, applying the same procedure to the Borel transform of $F$, followed by an inverse Borel transform, yields the Pad\'e--Borel approximant
\begin{equation}
    F_{\rm PB}(x)=\int_0^\infty \mathrm{d}t\,e^{-t}
    \left(c_4+\frac{c_6xt}{1-\frac{c_8}{2c_6}xt}\right).
    \label{eq:padeborel}
\end{equation}
By construction, both approximants reproduce the three known perturbative coefficients, whilst predicting different values for the first unknown coefficient, $c_{10}\simeq-0.0477$ and $-0.0715$, respectively.

Remarkably, both resummation prescriptions reproduce the MPS results to within $1\%$ throughout the weak-coupling regime, without fitting to the simulation data. At $g=0.5$, the Pad\'e approximant overestimates the transmission by $0.62\%$, whilst the Pad\'e--Borel approximant underestimates it by $0.42\%$. Both discrepancies remain slightly larger than the estimated numerical uncertainty.

\begin{figure*}[t]
\centering
\begin{subfigure}{0.48\textwidth}
\includegraphics[width=\columnwidth]{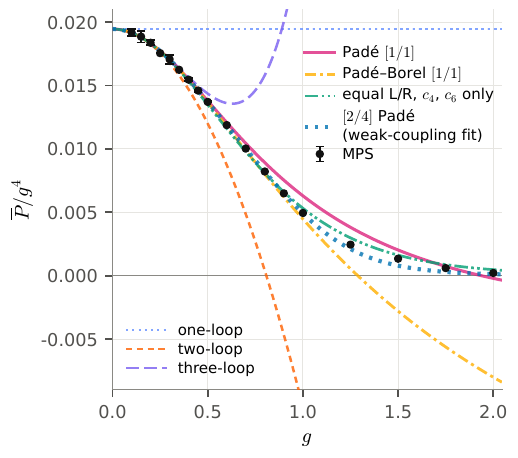}
\caption{}
\end{subfigure}
\hfill
\begin{subfigure}{0.48\textwidth}
\includegraphics[width=\columnwidth]{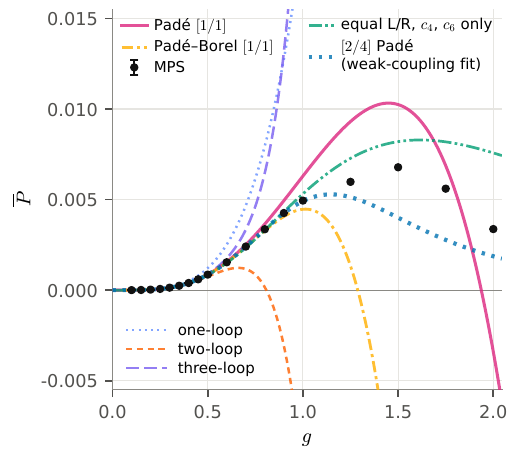}
\caption{}
\end{subfigure}
\caption{Transmission probability over the extended coupling range $0\leq g\leq 2$, showing (a) the normalised transmission probability $\bar P/g^4$ and (b) the transmission probability $\bar P$. The MPS results (black points) are compared with perturbation theory through three loops and the corresponding Padé and Padé–Borel resummations, together with the equal left/right dressing approximation. Also shown is a $[2/4]$ Padé approximant constrained by the three known perturbative coefficients and fitted to the seven precision MPS results at $g\leq 0.5$. All other curves are obtained without fitting to the MPS data. Error bars denote conservative estimates of the numerical uncertainty, where established.}
\label{fig:Pext}
\end{figure*}

\subsection{Factorisation and the strong-coupling regime}

A distinctive feature of tunnelling of the third kind is the spatial separation of the two interaction vertices contributing at leading order. At leading order the third-kind transmission is a single fermion loop carrying one trilinear vertex on each side of the wall: a vertex of strength $g_L$ in the left half-space and one of strength $g_R$ in the right, connected only by the fermion lines that cross the barrier. The amplitude is therefore proportional to $g_L g_R$, and therefore the  transmission to $g_L^2 g_R^2$. Crucially,  the radiative dressing of each vertex depends only on the couplings local to its own side of the wall. The all-orders amplitude is therefore expected to factorise accordingly,
\begin{equation}
  \mathcal{A}(g_L,g_R) \;=\; f_L(g_L^2)\,\mathcal{K}\,f_R(g_R^2)\,,
  \label{eq:pade-factorized}
\end{equation}
where $\mathcal{K}$ is a coupling-independent kernel describing propagation across the barrier, and each factor $f_{L,R}$ carries its own independent perturbative series. An important property of the theory for this factorisation to be valid, is that the dressing of fermion propagators across the barrier is also confined to the left or right sides at leading order -- that is the fermion is a free field apart from its coupling to the scalar, and no scalar propagator can cross the barrier. Thus, resumming the two series separately yields one Pad\'e approximant for the coupling per side. The natural approximant to the transmission is therefore not a typical generic bivariate rational function \cite{Chisholm:1973,Cuyt:1999,Bera:2023} but rather a \emph{product} of univariate approximants of the form $[L/M](g_L^2)\times[L/M](g_R^2)$. 

The simplest realisation of this approximation associates an identical $[0/1]$ Pad\'e approximant with each vertex, $f_L(x)=f_R(x)=(1+ux)^{-1}$. Setting $g_L=g_R=g$, squaring the amplitude and matching to the first two terms of Eq.~\eqref{eq:Fseries} gives
\begin{equation}
    \bar P_{\rm LR}=\frac{c_4g^4}{(1+ug^2)^4},
    \qquad u=-\frac{c_6}{4c_4}\simeq0.383.
    \label{eq:LR}
\end{equation}
We stress that the coefficients $c_4$ and $c_6$ are derived from perturbation theory entirely analytically.
Using only the one and two-loop contributions, this approximation provides an independent prediction for the three-loop coefficient, $c_8^{\rm LR}=5c_6^2/(8c_4)\simeq0.0285$, which is within $25\%$ of the calculated value.

Remarkably, despite using only the one and two-loop contributions, this factorised Pad\'e approximation reproduces the MPS results to within $1.6\%$ throughout the weak-coupling regime. At $g=0.5$, this represents an improvement of almost an order of magnitude over the two-loop prediction and a factor of three over the three-loop prediction. It also improves upon the conventional $[0/1]$ Pad\'e approximant constructed from the same perturbative coefficients, which differs from the MPS result by $2.61\%$ at this coupling. The precision of the simulations nevertheless allows us to resolve deviations from this simple factorised form, providing an opportunity to investigate the extent to which the two sides of the barrier can be treated independently.

\begin{figure*}[htbp]
\centering

\begin{subfigure}[b]{0.49\textwidth}
  \centering
  \resizebox{\linewidth}{!}{%
  \begin{tikzpicture}[scale=0.65,color=IBMblack]

    \fill[gray!15] (-0.8,-2.4) rectangle (0.8,2.4);
    \draw[gray!65] (-0.8,-2.4) -- (-0.8,2.4);
    \draw[gray!65] ( 0.8,-2.4) -- ( 0.8,2.4);

    \node[align=center,font=\small] at (0,1.90)
      {blocks\\$A, W, e$};
    \node[align=center,font=\small] at (0,-1.90)
      {passes\\$\nu,\bar\nu$};

    \coordinate (CL) at (-3.6,0);
    \coordinate (CR) at ( 3.6,0);
    \coordinate (LU) at (-2.1, 1.05);
    \coordinate (LD) at (-2.1,-1.05);
    \coordinate (RU) at ( 2.1, 1.05);
    \coordinate (RD) at ( 2.1,-1.05);

    \draw[tthree photon,draw=orange!75!black]
      (-6,0) -- (CL);
    \draw[tthree photon,draw=orange!75!black]
      (CR) -- (6,0);

    \node[orange!75!black] at (-4.85,0.59)
      {$A^\mu_{\mathrm{in}}$};
    \node[orange!75!black] at (4.85,0.59)
      {$A^\mu_{\mathrm{out}}$};

    \draw[tthree electron,draw=orange!75!black]
      (LD) -- (CL);
    \draw[tthree electron,draw=orange!75!black]
      (CL) -- (LU);
    \draw[tthree electron,draw=orange!75!black]
      (RU) -- (CR);
    \draw[tthree electron,draw=orange!75!black]
      (CR) -- (RD);

    \node[orange!75!black] at (-3.05,1.04) {$e(B)$};
    \node[orange!75!black] at ( 3.05,1.04) {$e(B)$};

    \draw[tthree weak,draw=orange!75!black]
      (LU) -- (LD);
    \draw[tthree weak,draw=orange!75!black]
      (RD) -- (RU);

    \node[orange!75!black] at (-2.65,0) {$W$};
    \node[orange!75!black] at ( 2.65,0) {$W$};

    \draw[tthree fermion,draw=blue!65!black]
      (LU) .. controls (-1,1.30)
      and (1,1.30) .. (RU);

    \draw[tthree fermion,draw=blue!65!black]
      (RD) .. controls (1,-1.30)
      and (-1,-1.30) .. (LD);

    \node[blue!65!black] at (-1.37, 1.4) {$\nu$};
    \node[blue!65!black] at ( 1.37,-1.4) {$\bar\nu$};

    \foreach \v in {CL,CR,LU,LD,RU,RD}
      \fill[blue!65!black] (\v) circle (1.7pt);

    \draw[thin] (-0.8,-2.50) -- (-0.8,-2.90);
    \draw[thin] ( 0.8,-2.50) -- ( 0.8,-2.90);

    \draw[{Stealth[length=1.6mm]}-{Stealth[length=1.6mm]}]
      (-0.8,-2.70) -- (0.8,-2.70)
      node[midway,fill=white,inner sep=2pt] {$d$};

  \end{tikzpicture}%
  }
  \caption{}
  \label{fig:t3k_sm_three_loop}
\end{subfigure}
\hfill
\begin{subfigure}[b]{0.49\textwidth}
  \centering
  \resizebox{\linewidth}{!}{%
  \begin{tikzpicture}[scale=0.65,color=IBMblack]

    \fill[gray!15] (-0.8,-2.4) rectangle (0.8,2.4);
    \draw[gray!65] (-0.8,-2.4) -- (-0.8,2.4);
    \draw[gray!65] ( 0.8,-2.4) -- ( 0.8,2.4);

    \node[align=center,font=\small] at (0,1.90)
      {blocks\\$\phi,\psi_1$};
    \node[align=center,font=\small] at (0,-1.90)
      {passes\\$\psi_2$};

    \coordinate (CL) at (-3.6,0);
    \coordinate (CR) at ( 3.6,0);
    \coordinate (LU) at (-2.1, 1.05);
    \coordinate (LD) at (-2.1,-1.05);
    \coordinate (RU) at ( 2.1, 1.05);
    \coordinate (RD) at ( 2.1,-1.05);

    \draw[tthree scalar,draw=orange!75!black]
      (-6,0) -- (CL);
    \draw[tthree scalar,draw=orange!75!black]
      (CR) -- (6,0);

    \node[orange!75!black] at (-4.85,0.35)
      {$\phi_{\mathrm{in}}$};
    \node[orange!75!black] at (4.85,0.35)
      {$\phi_{\mathrm{out}}$};

    \node[black,below left=0pt]
      at (CL) {$\kappa$};
    \node[black,below right=0pt]
      at (CR) {$\kappa$};

    \draw[tthree scalar,draw=orange!75!black]
      (CL) -- (LU);
    \draw[tthree scalar,draw=orange!75!black]
      (CL) -- (LD);
    \draw[tthree scalar,draw=orange!75!black]
      (RU) -- (CR);
    \draw[tthree scalar,draw=orange!75!black]
      (RD) -- (CR);

    \node[orange!75!black] at (-3.05,0.7) {$\phi$};
    \node[orange!75!black] at ( 3.05,0.7) {$\phi$};

    \draw[tthree fermion,draw=orange!75!black]
      (LD) -- (LU);
    \draw[tthree fermion,draw=orange!75!black]
      (RU) -- (RD);

    \node[orange!75!black] at (-2.5,0) {$\psi_1$};
    \node[orange!75!black] at ( 2.5,0) {$\psi_1$};

    \draw[tthree fermion,draw=blue!65!black]
      (LU) .. controls (-1,1.30)
      and (1,1.30) .. (RU);

    \draw[tthree fermion,draw=blue!65!black]
      (RD) .. controls (1,-1.30)
      and (-1,-1.30) .. (LD);

    \node[blue!65!black] at (-1.37, 1.5) {$\psi_2$};
    \node[blue!65!black] at ( 1.37,-1.5) {$\bar\psi_2$};

    \foreach \v in {CL,CR,LU,LD,RU,RD}
      \fill[blue!65!black] (\v) circle (1.7pt);

    \node[black,above left=0pt]
      at (LU) {$g$};
    \node[black,below left=0pt]
      at (LD) {$g$};
    \node[black,above right=0pt]
      at (RU) {$g$};
    \node[black,below right=0pt]
      at (RD) {$g$};

    \draw[thin] (-0.8,-2.50) -- (-0.8,-2.90);
    \draw[thin] ( 0.8,-2.50) -- ( 0.8,-2.90);

    \draw[{Stealth[length=1.6mm]}-{Stealth[length=1.6mm]}]
      (-0.8,-2.70) -- (0.8,-2.70)
      node[midway,fill=white,inner sep=2pt] {$d$};

  \end{tikzpicture}%
  }
  \caption{}
  \label{fig:t3k_yukawa_three_loop}
\end{subfigure}

\caption{Higher-order realisations of tunnelling of the third kind.
(a) Representative three-loop Standard Model contribution
to tunnelling of the third kind, following
Ref.~\cite{Gies:2009wx}. Double electron lines denote
propagators dressed by the external magnetic background
$B$. Other contributions to the full amplitude are not shown.
(b) Three-loop Yukawa analogue in which only $\psi_2$
can propagate across the barrier. The triangular diagrams
generate effective one-loop $\phi\bar\psi_2\psi_2$
conversion vertices on either side of the barrier.}
\label{fig:t3k_higher_order}
\end{figure*}
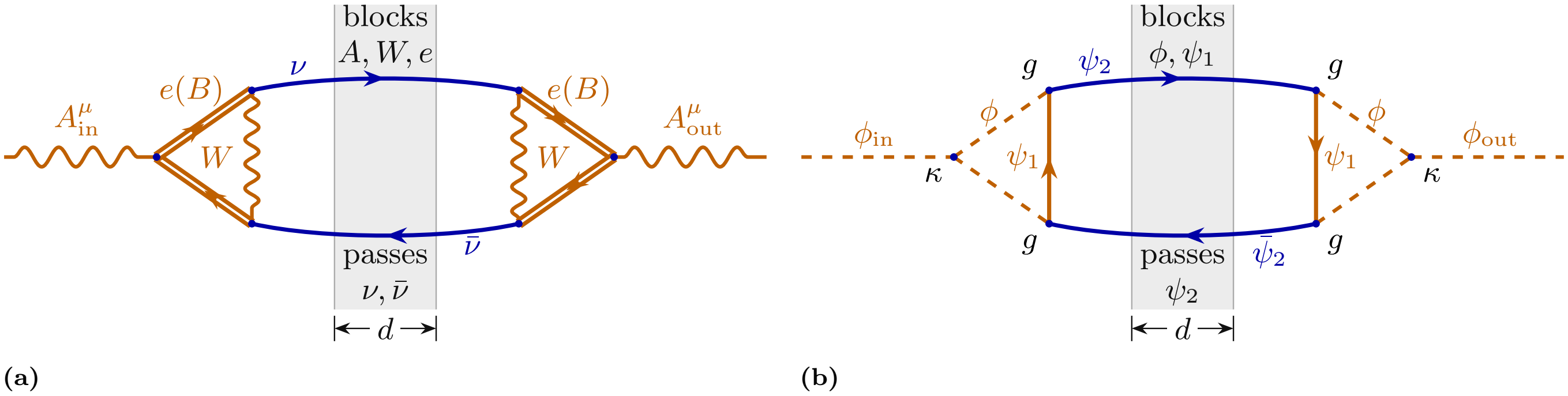

Some insight into the origin of these deviations can be obtained by examining the two-loop contribution. In our renormalisation scheme, corrections to the fermion-mediated mixing across the barrier contribute $-0.02964$ to $c_6=-0.02978$, whilst the dressing of the scalar fields on either side largely cancels against the normalisation.

Figure~\ref{fig:Pext} extends the comparison to $g=2$. Whilst the reduced transmission $F$ decreases monotonically throughout the range considered, the transmission $\bar P$ reaches its largest sampled value of $6.78\times10^{-3}$ at $g=1.5$, before decreasing to $3.37\times10^{-3}$ at $g=2$.

The conventional Pad\'e and Pad\'e--Borel approximants eventually yield unphysical negative transmission probabilities. The factorised approximation, however, remains positive for $u>0$ and necessarily exhibits a maximum at
\begin{equation}
    g_{\rm max}=\frac{1}{\sqrt{u}}
    =\sqrt{-\frac{4c_4}{c_6}}\simeq1.62.
\end{equation}
Interestingly, this lies close to the apparent maximum in the MPS simulations, although the predicted transmission of $8.29\times10^{-3}$ exceeds the largest simulated value by $22\%$. The existence of this maximum depends on the renormalisation prescription. In particular, omitting the fermion-mass counterterm reverses the sign of $c_6$, such that the same approximation develops a pole at positive coupling. It is conceivable that at $g\sim 2$ the very high order dressing of the fermion propagator across the barrier begins to enter. 

To investigate whether the strong-coupling behaviour can be anticipated from the weak-coupling simulations, we additionally consider a $[2/4]$ Pad\'e approximant of the form
\begin{equation}
    \bar P_{\rm fit}~=~\frac{c_4x^2}
    {1+b_1x+b_2x^2+b_3x^3+b_4x^4}~,
\label{eq:P24}
\end{equation}
where $x=g^2$. Matching to perturbation theory through three loops fixes $b_1=-c_6/c_4$ and $b_2=b_1^2-c_8/c_4$. The remaining coefficients are determined by a least-squares fit to the seven MPS results in Fig.~\ref{fig:Fweak}, weighted by the inverse squares of their estimated numerical uncertainties, yielding $b_3=0.562$ and $b_4=0.456$.

Despite being fitted exclusively to the weak-coupling results at $g\leq0.5$, this approximation reproduces the MPS results over the range $0.6\leq g\leq1$ with a mean absolute relative deviation of just $0.2\%$, compared with $3.1\%$ for the factorised approximation. The fitted coefficients are, however, strongly anti-correlated, and excluding the point at $g=0.5$ shifts the predicted maximum from $g\simeq1.15$ to $g\simeq1.0$.

Neither approximation quantitatively reproduces the MPS results over the entire coupling range. Beyond $g=0.5$, only a single numerical resolution is available at each coupling, and at $g=2$ the variation in $P_{\rm trans}(t)$ across the averaging window reaches $27\%$ of its mean. Establishing the strong-coupling behaviour will therefore require further convergence studies and an independent determination of the physical masses along the coupling trajectory.


\section{Discussion and outlook}

We have shown that tunnelling of the third kind, a genuinely relativistic, beyond-Born field-theoretic process, can be simulated non-perturbatively on a quantum-computing framework, implemented here with tensor networks. The measured transmission reproduces strict perturbation theory at weak coupling and is captured at strong coupling by a factorised Pad\'e approximant whose structure follows directly from the geometry of the problem: because the two interaction vertices sit on opposite sides of the wall and dress independently, the two-variable approximant collapses onto a product of single-coupling Pad\'e approximants, one per side. The quality of this factorised form is therefore a direct diagnostic of the left--right decoupling that defines the effect. That a higher-order effect can be resolved to this accuracy establishes such platforms as candidates for precision non-perturbative physics, rather than merely qualitative, field-theoretic computation.

Indeed, at stronger coupling the transmission develops non-trivial structure, an apparent maximum near $g\simeq1.5$, that lies beyond the reach of the perturbative and resummed curves; it would be interesting to establish this behaviour quantitatively,  which would require further convergence studies. We leave such study to future work.

The framework presented here, invites extension to processes in which transmission first occurs at even higher order, where it becomes an especially stringent probe of the virtual structure of the vacuum. Indeed, the Standard Model itself realises the effect: in a strong magnetic field a photon may cross an opaque wall via a virtual neutrino--antineutrino pair \cite{Gies:2009wx}, the photon--neutrino conversion being generated at one loop, so that two such vertices joined by a neutrino pair give a three-loop contribution to the cross-wall photon two-point function (Fig.~\ref{fig:t3k_higher_order}(a)); the magnetic background admits the otherwise gauge-forbidden triangle vertex ${\cal L}_{\rm eff}\supset F^{\rm ext}_{\mu\nu}f^{\mu\rho}\, \bar\nu\gamma^\nu P_L\, i\partial_\rho\nu$. A purely scalar analogue, with a real scalar $\phi$ and two fermions $\psi_{1,2}$ interacting through
\begin{equation}
  \mathcal L_{\mathrm{int}}
 ~ =~-g\phi\bigl(\bar\psi_1\psi_2+\bar\psi_2\psi_1\bigr)
   -\frac{\kappa}{3!}{:\!\phi^3\!:}-\frac{\lambda}{4!}{:\!\phi^4\!:}~,
  \label{eq:t3k_two_fermion_interaction}
\end{equation}
likewise produces T3K first at three loops (Fig.~\ref{fig:t3k_higher_order}(b)), with $\Pi_{LR}\propto\kappa^2 g^4$. This realisation would be particularly clean on symmetry grounds: in the absence of the cubic coupling the interactions possess a $\mathbb{Z}_2$ symmetry ($\phi\to-\phi$, $\psi_1\to-\psi_1$, $\psi_2\to\psi_2$) which, because $\phi$ and $\psi_1$ are each confined to one side of the wall, is enhanced to an independent $\mathbb{Z}_{2,L}\times\mathbb{Z}_{2,R}$. The cross-wall correlator $\langle\Omega|\phi(x_L)\phi(x_R)|\Omega\rangle$ violates this larger symmetry, and can be generated only through the two cubic vertices, so that a non-zero transmission would be an unambiguous, symmetry-protected signature of a genuinely higher-order field-theoretic process. Simulating these higher-order realisations, and scaling the present approach towards the hybrid oscillator--qubit hardware on which it is ultimately intended to run, are natural directions for future work.\\

\paragraph{\textbf{Acknowledgements}} S. A. Abel acknowledges support from STFC under Grant No. ST/X000745/1. We acknowledge the use of ChatGPT (Astra 6.2, OpenAI) and Claude (Opus 5.5, Anthropic) as coding assistants during development and refactoring of the tensor network codes, and for language editing. The authors remain fully responsible for the results and content of the manuscript.

\bibliographystyle{inspire}
\bibliography{refs}{}

\end{document}